\documentclass[11pt]{article}

\usepackage{arxiv}

\usepackage[T1,T2A]{fontenc}
\usepackage[utf8]{inputenc}
\usepackage[russian,english]{babel}
\usepackage{authblk}
\usepackage{hyperref}
\usepackage{url}
\usepackage{booktabs}
\usepackage{amsfonts}
\usepackage{nicefrac}
\usepackage{microtype}
\usepackage{graphicx,tikz}
\usepackage{xcolor}
\usepackage[numbers,sort&compress]{natbib}
\usetikzlibrary{arrows.meta,positioning,fit,backgrounds,calc}
\usepackage{caption}
\DeclareCaptionLabelSeparator{bar}{ | }
\newcommand{\ru}[1]{\foreignlanguage{russian}{#1}}

\title{A longitudinal dataset of courses, competencies and prerequisites from Russian university work programmes}

\date{}
\author[*]{Tatiana Otbetkina}
\author[  \hspace{-1ex}]{Maria Kovalchuk}
\author[  \hspace{-1ex}]{Maksim Malykh}
\author[  \hspace{-1ex}]{Daria Taniushkina}
\author[  \hspace{-1ex}]{Nataliia Fedotova}
\author[  \hspace{-1ex}]{Yury Rishko}
\author[  \hspace{-1ex}]{Yury Maximov}
\author[  \hspace{-1ex}]{Aleksandr Volkov}
\affil[*]{Corresponding author: otbetkina.ta@misis.ru}

\renewcommand{\shorttitle}{A longitudinal dataset of Russian university work programmes}

\hypersetup{
pdftitle={A longitudinal dataset of courses, competencies and prerequisites from Russian university work programmes},
pdfauthor={Tatiana Otbetkina, Maria Kovalchuk, Maksim Malykh, Daria Tanuishkina, Nataliia Fedotova, Yury Rishko, Yury Maximov, Aleksandr Volkov},
}

\begin{document}
\maketitle

\begin{abstract}
Russian universities must publish a work programme for every discipline on their websites, but only as PDFs whose layouts differ between institutions. We present a dataset that turns these documents into discipline-level records of hours, credits, semesters, competencies and indicators, prerequisites and postrequisites, thematic-plan topics and dated editions. The core is a panel for NUST MISIS (Moscow) with 75{,}189 work programmes from admission cohorts 2015--2026 and 1{,}374 study plans. A document-level index of 45{,}322 records from 10 further Russian universities and 27{,}636 catalogue courses from 7 US and European universities extend it. Full documents are not redistributed: the tables hold extracted fields, including short verbatim text, and every work programme and index record carries the SHA-256 of its source document and a locator to a public copy. In a blind human transcription of 90 randomly sampled work programmes, all ten checked fields were correct in 90\% of documents (95\% interval 82--95\%). The dataset supports studies of curriculum structure, prerequisite networks and change between editions.
\end{abstract}

\section*{Background \& Summary}
Open curriculum datasets come from course catalogues and syllabi. Course-Skill Atlas maps over three million syllabi from U.S. institutions to occupational skills~\cite{sabet2024courseskill}. Turaev and colleagues parsed catalogue prerequisites into conjunctive normal form for twenty-two universities of the United Arab Emirates~\cite{turaev2026uae} and for a multi-institution Middle East corpus~\cite{turaev2026corpus}. Course listings from eleven U.S. universities were used to recover concept prerequisite relations~\cite{liang2017prereq}, and massive open online course (MOOC) platforms and online university lecture collections have yielded concept and prerequisite repositories~\cite{yu2020mooccube,li2019lecturebank}. These sources do not describe the work programme, the mandatory document that, in the Russian system, defines each discipline.

In the Russian Federation an educational programme consists of a study plan, a calendar schedule and a work programme (\ru{рабочая программа дисциплины}, abbreviated РПД in Russian; \texttt{rpd} in the released tables) for each discipline. The work programme is a mandatory component of the programme, and universities must publish the programme and its components in the \ru{«Сведения об образовательной организации»} section of their websites (Federal Law no.~273-FZ ``On education in the Russian Federation'', art.~2(9) and art.~29(2); currently the Requirements approved by Order of the Federal Service for Supervision in Education and Science no.~1493 of 4 August 2023, item~10, in force since 1 September 2024; earlier, Order no.~831 of 14 August
2020). The law does not fix the layout of a work programme. At the National University of Science and Technology MISIS (NUST MISIS), as at most universities we screened, a work programme states its hours by activity type, credits, place in the programme with its prerequisites and postrequisites, the competencies it develops with their indicators, and a thematic plan, although some universities omit some of these sections (see Technical Validation). Because the documents are reissued for successive admission cohorts, the disclosure pages hold several editions of the same course. The open curriculum datasets cited above are built from catalogue entries, not from these documents.

This Data Descriptor releases three layers (Figure 1). For one university, NUST MISIS, the work programmes and study plans of admission cohorts 2015--2026 are parsed into linked discipline-level tables (Methods, MISIS acquisition and parsing). For 10 further Russian universities, the published work programmes and plans are indexed at document level, without parsed fields (Methods, Further Russian universities). A single-snapshot layer of catalogue courses from 7 US and European universities allows catalogue-level comparisons such as course counts per department and the presence of prerequisite statements. The tables can be used to study curriculum structure, prerequisite networks and changes between editions at NUST MISIS.
Federal educational standards define universal competencies (abbreviated \ru{УК} in Russian), but universities are entitled to define their own wordings. The released tables therefore keep each code together with its wording (\texttt{plan\_competencies}, \texttt{rpd\_competencies}), and the index of further universities carries no competency fields.

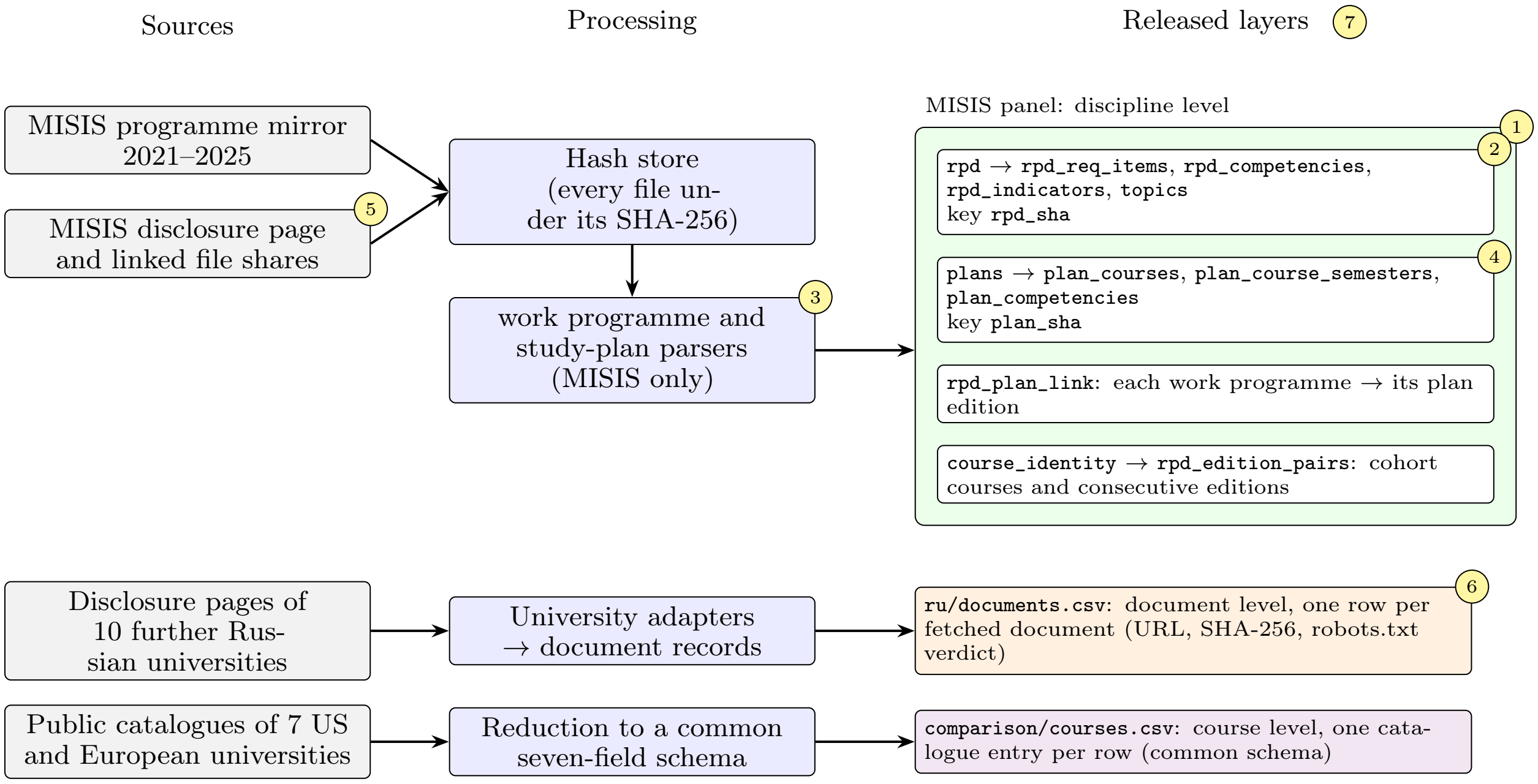
\begin{figure}[h!]
\centering
\resizebox{\linewidth}{!}{\begin{tikzpicture}[
  node distance=4mm and 9mm,
  box/.style={draw, rounded corners=2pt, align=center, font=\footnotesize, text width=40mm, inner sep=3pt, fill=#1},
  box/.default=white,
  tbl/.style={draw, rounded corners=2pt, align=left, font=\scriptsize, text width=62mm, inner sep=3pt, fill=#1},
  tbl/.default=white,
  arr/.style={-{Stealth[length=2mm]}, thick},
  hdr/.style={font=\footnotesize\bfseries},
  chk/.style={circle, draw, fill=yellow!45, font=\tiny\bfseries, inner sep=0pt, minimum size=3.8mm}]
\node[box=gray!10] (mir) {MISIS programme mirror\\ 2021--2025};
\node[box=gray!10, below=of mir] (dis) {MISIS disclosure page\\ and linked file shares};
\coordinate (m1) at ($(mir)!0.5!(dis)$);
\node[box=blue!8, anchor=west] (hash) at ($(m1 -| mir.east)+(9mm,0)$) {Hash store\\ (every file under its SHA-256)};
\node[box=blue!8, below=6mm of hash] (pars) {work programme and study-plan parsers\\ (MISIS only)};
\node[tbl, anchor=north west] (t1) at ($(mir.north -| hash.east)+(14mm,-5mm)$)
  {\texttt{rpd} $\rightarrow$ \texttt{rpd\_req\_items}, \texttt{rpd\_competencies}, \texttt{rpd\_indicators}, \texttt{topics}\\ key \texttt{rpd\_sha}};
\node[tbl, below=2.5mm of t1] (t2)
  {\texttt{plans} $\rightarrow$ \texttt{plan\_courses}, \texttt{plan\_course\_semesters}, \texttt{plan\_competencies}\\ key \texttt{plan\_sha}};
\node[tbl, below=2.5mm of t2] (t3) {\texttt{rpd\_plan\_link}: each work programme $\rightarrow$ its plan edition};
\node[tbl, below=2.5mm of t3] (t4) {\texttt{course\_identity} $\rightarrow$ \texttt{rpd\_edition\_pairs}: cohort courses and consecutive editions};
\begin{scope}[on background layer]
  \node[draw, rounded corners=3pt, fill=green!8, fit=(t1)(t4), inner sep=2.5mm] (grp) {};
\end{scope}
\node[font=\scriptsize\bfseries, anchor=south west] at (grp.north west) {MISIS panel: discipline level};
\node[tbl=orange!12, below=7mm of grp.south west, anchor=north west] (t5)
  {\texttt{ru/documents.csv}: document level, one row per fetched document (URL, SHA-256, robots.txt verdict)};
\node[tbl=violet!10, below=4mm of t5] (t6)
  {\texttt{comparison/courses.csv}: course level, one catalogue entry per row (common schema)};
\node[box=gray!10] (ru)  at (t5 -| mir) {Disclosure pages of\\ 10 further Russian universities};
\node[box=gray!10] (cat) at (t6 -| mir) {Public catalogues of 7 US\\ and European universities};
\node[box=blue!8]  (ad)  at (t5 -| hash) {University adapters\\ $\rightarrow$ document records};
\node[box=blue!8]  (sch) at (t6 -| hash) {Reduction to a common\\ seven-field schema};
\draw[arr] (mir.east) -- (hash.west);
\draw[arr] (dis.east) -- (hash.west);
\draw[arr] (hash) -- (pars);
\draw[arr] (pars.east) -- (pars.east -| grp.west);
\draw[arr] (ru) -- (ad);   \draw[arr] (ad)  -- (t5);
\draw[arr] (cat) -- (sch); \draw[arr] (sch) -- (t6);
\node[hdr, anchor=south] (hS) at ([yshift=7mm]mir.north) {Sources};
\node[hdr, anchor=south] at (hS.south -| hash) {Processing};
\node[hdr, anchor=south] (hR) at (hS.south -| grp) {Released layers};
\node[chk] at (grp.north east) {1};
\node[chk] at (t1.north east)  {2};
\node[chk] at (pars.north east){3};
\node[chk] at (t2.north east)  {4};
\node[chk] at (dis.north east) {5};
\node[chk] at (t5.north east)  {6};
\node[chk, right=1.5mm of hR]  {7};
\end{tikzpicture}}
\caption{Structure of the dataset. Left, sources; middle, processing; right, released layers with their granularity, main tables and join keys. Numbered markers show Technical Validation checks: 1, acceptance gates (whole MISIS panel); 2, blind transcription; 3, reproducibility of the field rules; 4, plan consistency; 5, SHA-256 re-check of file-share files; 6, section detection on samples from further universities; 7, exclusion of synthetic files from the release.}
\label{fig:structure}
\end{figure}

\section*{Methods}
\subsection*{MISIS: acquisition and parsing}

Two sources were merged, as displayed in Figure \ref{fig:structure}. The first is a mirror of the university's programme document folders for 2021--2025, provided by a co-author at NUST MISIS (30{,}637 unique work programmes and 874 study plans; 935 files filed as plans). The mirror consists of 23 archives, all of which are also published in a public file share of the university linked from its disclosure page; \texttt{misis/source\_archives.csv} gives the SHA-256, size and public download URL of each. The second is the MISIS disclosure page \url{https://misis.ru/sveden/education/eduop/}, crawled in November 2026 together with the public file shares linked from it. From the page, 40{,}641 files were downloaded, with 0 failures.
Every file is stored under its SHA-256. The site's robots.txt disallows the disclosure path.

Text was extracted per page from the PDFs, which are generated by the university's planning system and carry a text layer. Work programmes were parsed section by section:
\begin{itemize}
\item the title page (course title, plan code);
\item approval dates;
\item §2, place of the discipline, with numbered prerequisite (2.1.N) and postrequisite (2.2.N) items;
\item §3, competencies with know/can/own indicators;
\item §4, thematic-plan rows with activity type;
\item §5, assessment, kept as a hash.
\end{itemize}
Study plans were parsed from the coordinates of the planning-system PDF export:
\begin{itemize}
\item the course table per year;
\item the competency directory;
\item the distribution page;
\item the summary page.
\end{itemize}
Each work programme is linked to the edition of its study plan, and each §2 item is resolved to a plan row where possible. Unresolved items are kept with their match status.

The edition date of a work programme is the date of the academic council approval printed in the document. Where that is absent, the date comes from alternative wordings, and as a last resort from the PDF creation date; the column \texttt{edition\_date\_source} records which rule applied. Documents from the two sources were deduplicated by a content key. The merged panel holds 75{,}189 work programmes (30{,}637 from the mirror and 44{,}552 from the disclosure page and its file shares that were not already in the mirror), 81 programmes and 547 plan families. Of the 1{,}878 files filed as study plans, 1{,}374 are study plans; 452 are other documents filed with the plans and 52 are reviews of programmes. These 504 files carry no plan code, cannot be linked, and are kept in \texttt{plans} for provenance only (column \texttt{doc\_type}). For 2,358 work programmes that print course years instead of semesters (mostly part-time), \texttt{rpd.semesters\_derived} maps course year (k $\rightarrow 2k-1, 2k$); the course may run in only one of them; \texttt{rpd.semesters} keeps the printed value.

A \emph{cohort course} is the set of work programmes with the same normalised plan code (with the \texttt{.plx} suffix removed), which identifies programme, profile, and admission cohort, and the same normalised title. An \emph{edition} of a cohort course is a distinct edition date among its work programmes. Several work programmes can share one edition date, either as re-exports with identical content or as documents with different content; \texttt{course\_identity.ambiguity} flags both cases.

\subsection*{Further Russian universities}
We screened 86 candidate universities by fetching their \texttt{/sveden/education/} page and classifying the itemprop microdata of the programme table. 14 pages link a file for each discipline directly; 3 link one archive per programme; 25 link one document or sub-page per programme; 21 had no usable microdata; 21 were unreachable from the crawl location; 2 had no work-programme links. The candidate list is not a census of Russian universities. 

Section detection was tested on capped samples from 10 universities of the released index (Table~\ref{tab:ru}). For the selected universities, university-specific adapters follow the link from the programme table to the files. Each link is assigned to a cohort from the page label or the row field, never from link order. Each fetch is recorded with its robots.txt verdict, HTTP status, size and SHA-256; the verdict was recorded, not enforced (see the Ethics Statement). Requests were limited to about one per two seconds per host, and the crawler identified itself with a fixed descriptive User-Agent. The crawl was stopped on 15 November 2026 and released as a slice of 45{,}322 document records (43.8~GB of source files, not redistributed). The slice covers the 10 universities in Table~\ref{tab:ru}, each crawled from the entry page given there.

\begin{table}[h]\centering\footnotesize
\caption{Ten further Russian universities were sampled for section detection, the crawl is released in \texttt{ru/documents.csv} (column \texttt{univ}).}
\label{tab:ru}
\begin{tabular}{p{52mm}llp{50mm}r}
\toprule
University & Abbr. & \texttt{univ} & Entry page of the crawl & Records \\
\midrule
Moscow Institute of Physics and Technology & MIPT & \texttt{MIPT} & \url{https://mipt.ru/sveden/education/eduop} & 17{,}467 \\
RUDN University & RUDN & \texttt{rudn} & \url{https://www.rudn.ru/sveden/education/eduop/} & 6{,}301 \\
Industrial University of Tyumen & TIU & \texttt{tyuiu} & \url{https://www.tyuiu.ru/sveden/education/eduop/} & 3{,}772 \\
Tomsk State University of Control Systems and Radioelectronics & TUSUR & \texttt{tusur} & \url{https://tusur.ru/sveden/education/eduop} & 3{,}567 \\
Tver State University & TvSU & \texttt{tversu} & \url{https://tversu.ru/sveden/education/eduop/} & 2{,}957 \\
South Ural State University & SUSU & \texttt{SUSU} & \url{https://www.susu.ru/ru/about/official/plans} & 2{,}870 \\
Ulyanovsk State University & UlSU & \texttt{ulsu} & \url{https://www.ulsu.ru/ru/sveden/education/} & 2{,}840 \\
Peter the Great St.\ Petersburg Polytechnic University & SPbPU & \texttt{spbpu} & \url{https://www.spbstu.ru/sveden/education/} & 2{,}072 \\
Russian State University for the Humanities & RSUH & \texttt{rsuh} & \url{https://www.rsuh.ru/sveden/education/} & 1{,}775 \\
Chelyabinsk State University & ChelSU & \texttt{csu} & \url{https://www.csu.ru/sveden/education/eduop/} & 1{,}701 \\
\bottomrule
\end{tabular}
\end{table}

\subsection*{Comparison layer}
Course catalogues of seven US and European universities were collected through their public catalogue interfaces in January--February 2026. For four catalogues only the subjects or schools listed in Table~\ref{tab:cat} were collected, and the KTH table holds 4{,}768 of the 24{,}002 courses offered by the API. The records are reduced to a common eight-field schema: course identifier, title, units, department, level, prerequisites, university, and catalogue description.

\begin{table}[h]\centering\footnotesize
\caption{Sources of the comparison layer. Access date is the fetch date recorded in each source manifest.}
\label{tab:cat}
\begin{tabular}{lp{68mm}llr}
\toprule
University & Source & Catalogue & Accessed & Courses \\
\midrule
MIT & FireRoad course API, \url{https://fireroad.mit.edu/courses/all?full=true} & current & 16 Jan 2026 & 6{,}944 \\
UC Berkeley & Berkeley Academic Guide, CSV export, \url{https://undergraduate.catalog.berkeley.edu/courses} & 2025--26 & 5 Feb 2026 & 11{,}113 \\
KTH & KOPPS API v2, \url{https://api.kth.se/api/kopps/v2} & current & 5 Feb 2026 & 4{,}768 \\
Stanford & ExploreCourses, \url{https://explorecourses.stanford.edu/search}; 16 subjects & 2025--26 & 5 Feb 2026 & 2{,}663 \\
UIUC & Course Explorer API, \url{https://courses.illinois.edu/cisapp/explorer/schedule}; 14 subjects & Fall 2024 & 5 Feb 2026 & 860 \\
Cornell & Class Roster API, \url{https://classes.cornell.edu/api/2.0}; 13 subjects & Fall 2024 & 5 Feb 2026 & 842 \\
Edinburgh & Degree Regulations and Programmes of Study, \url{https://www.drps.ed.ac.uk}; 10 schools & 2025--26 & 5 Feb 2026 & 446 \\
\bottomrule
\end{tabular}
\end{table}

\section*{Data Records}
All dates in the tables are ISO 8601 strings (YYYY-MM-DD). The data archive contains:
\begin{itemize}
\item \texttt{misis/}: 20 Parquet tables. Work programmes (\texttt{rpd}) join to their prerequisite and postrequisite items (\texttt{rpd\_req\_items}, \texttt{prereq\_links}), competencies (\texttt{rpd\_competencies}), indicators (\texttt{rpd\_indicators}) and thematic-plan rows (\texttt{topics}) by \texttt{rpd\_sha}. Study plans (\texttt{plans}) join to their courses, semesters and competencies by \texttt{plan\_sha}. \texttt{rpd\_plan\_link} links each work programme to its plan edition, \texttt{course\_identity} defines cohort courses, and \texttt{rpd\_edition\_pairs} pairs consecutive editions of the same course. \texttt{doc\_sources} gives the source locator of every document: a URL, or the SHA-256 of a source archive and the member path inside it. \texttt{source\_archives.csv} gives the public download URL of each source archive.
\item \texttt{ru/documents.csv}: one row per fetched document. It has the university, document kind, programme code, name, profile, level and form, the cohort with its assignment method, the discipline and link text, the official URL, the member path for archive contents, the SHA-256, the size, the integrity status, the HTTP status and the robots.txt verdict.
\item \texttt{comparison/courses.csv}: catalogue courses in the common schema.
\item The release includes \texttt{README.md} with the data dictionary for all columns, \texttt{SHA256SUMS}, and \texttt{release\_values.json}. The other counts quoted in this paper are in the validation archive (acquisition, gate and transcription result files).
\end{itemize}

\section*{Data Overview}
The MISIS panel contains 48{,}031 cohort courses. Of these, 16{,}355 have two or more editions (41{,}780 work programmes), and 35 programmes span five or more edition years. \texttt{rpd\_edition\_pairs} holds 22{,}110 pairs of consecutive editions in 15{,}665 cohort courses. A pair is not formed where an edition date holds several work programmes with different content, or where a course has no title or plan code; for this reason 690 cohort courses with two or more editions have no pair. Tables hold 2{,}085{,}548 prerequisite and postrequisite items, 213{,}113 distinct competency rows, 872{,}770 indicators and 1{,}791{,}167 thematic-plan rows.
Study plans and links to them are concentrated in the cohorts of the mirror (Table~\ref{tab:cohorts}). No study plan was found for cohort 2015 and fewer than 50 per cohort for 2016--2020, so most work programmes of these cohorts are not linked to a plan; from 2021 nearly all are.
The Russian index covers 10 universities (Table \ref{tab:ru}) with 8{,}835 records of secondary vocational and secondary general programmes run by these universities, 1{,}534 detached signature files and 1{,}309 web pages; filter on \texttt{level} and \texttt{doc\_kind}. Cohorts 2023--2026 account for 92\% of records. The comparison layer (Table \ref{tab:cat}) holds 27{,}636 courses.
\begin{table}[h]\centering\footnotesize
\caption{MISIS panel by admission cohort: work programmes, study plans (\texttt{doc\_type} = plan) and the share of work programmes linked to a study plan (\texttt{rpd\_plan\_link}). In total, 2{,}475 work programmes and 11 plans have no cohort.}
\label{tab:cohorts}
\resizebox{\linewidth}{!}{\begin{tabular}{lrrrrrrrrrrrr}
\toprule
Cohort & 2015 & 2016 & 2017 & 2018 & 2019 & 2020 & 2021 & 2022 & 2023 & 2024 & 2025 & 2026 \\
\midrule
Work programmes & 919 & 1{,}241 & 3{,}162 & 4{,}759 & 5{,}803 & 6{,}985 & 4{,}714 & 6{,}522 & 13{,}769 & 11{,}456 & 8{,}373 & 5{,}011 \\
Study plans & 0 & 8 & 16 & 10 & 40 & 40 & 167 & 127 & 285 & 293 & 262 & 115 \\
Linked (\%) & 0 & 20 & 16 & 12 & 29 & 42 & 100 & 100 & 100 & 100 & 99.7 & 89.7 \\
\bottomrule
\end{tabular}}
\end{table}

\section*{Technical Validation}
\begin{itemize}
\item \textbf{Acceptance gates.} The MISIS panel was checked against 10 acceptance gates enforced in code, and all pass: provenance, extraction, automated spot-check, reproducibility, coverage, internal consistency of plans, personal-data columns, raw files untouched, deduplication and acquisition completeness.
\item \textbf{Blind transcription.} 90 work programmes were drawn at random from the released panel, 30 from each source (mirror, disclosure page, file shares); within a source, a systematic sample over documents ordered by edition date spreads the draw over edition years in proportion to their size (the sampling script is in the code archive). One annotator transcribed each document from the PDF following a written protocol, without access to the parser output (about 10 minutes per document). The transcribed fields are title, plan code, block index, council-approval date, credits, total hours, semesters, the §2.1 prerequisite and §2.2 postrequisite items, the §3 competency codes, and the numbers of indicators and of §4 thematic-plan rows. Each disagreement between transcription and parser output (32 field values and 21 items) was checked against the PDF by a second person, who recorded whether the parser, the annotator or both were wrong; only parser errors count against the dataset. The protocol, its dated change log, the transcriptions, the verdicts and the scoring scripts are in the validation archive.

All ten fields were correct in 89.8\% of work programmes (panel estimate weighted by source size; 95\% Clopper--Pearson interval with Korn--Graubard effective sample size, 81.6--95.2\%; a percentile bootstrap with 4{,}000 resamples within sources gives 82.9--95.3\%). Table~\ref{tab:accuracy} gives each field by source. Errors concentrate in the file-share documents and in single documents whose layout the parser did not read.
Of 2{,}868 parsed §2 items none was wrong, and 1 was missed (precision 1.000, recall 0.9997). Counted per document, all §2 items were correct in 89 of 90 work programmes (exact 95\% interval 94.0--99.97\%).

\begin{table}[h]\centering\footnotesize
\caption{Blind-transcription check: work programmes with a correct parsed value, by field and source (30 documents each), the panel estimate weighted by source size with its 95\% Clopper--Pearson interval (Korn--Graubard effective sample size).}
\label{tab:accuracy}
\begin{tabular}{lcccl}
\toprule
Field & Mirror & Disclosure page & File shares & Panel \\
\midrule
Title & 27 & 30 & 29 & 95.5\% (88.4--98.8) \\
Plan code, Block index, Credits, Competencies & 30 & 30 & 30 & 100\% (96.0--100)\\
Council-approval date & 30 & 30 & 29 & 99.5\% (95.1--100) \\
Total hours & 28 & 29 & 29 & 95.3\% (87.7--98.9) \\
Semesters & 29 & 30 & 30 & 98.6\% (92.6--100) \\
Number of indicators & 29 & 30 & 29 & 98.2\% (92.7--99.9) \\
Number of §4 rows & 30 & 30 & 27 & 98.6\% (93.5--99.9) \\
\midrule
All ten fields & 26 & 29 & 23 & 89.8\% (81.6--95.2) \\
\bottomrule
\end{tabular}
\end{table}

\item \textbf{Reproducibility.} Re-running the field rules on the stored text reproduced title, plan code, approval date and topic set for 30{,}637 of 30{,}637 mirror documents. Re-parsing 200 documents from the disclosure page gave 0 mismatches.
\item \textbf{Plan consistency.} In the 53 study plans that carry both a summary page and course pages, the summary credits agree with the course pages in all 1{,}645 shared course rows. A further 218 study plans have a summary page but no course pages, and their courses are taken from the summary.
\item \textbf{File shares.} SHA-256 was re-checked for 2{,}938 matched file-share files: 2{,}932 were byte-identical, 2 differed only in PDF metadata, 4 could not be re-downloaded, and there were 0 blocking mismatches.
\item \textbf{Further Russian universities.} Section detection was measured on capped samples of two programmes and two cohorts per university: 2{,}680 documents from 10 universities. The per-university detection rates are in the validation archive and vary widely. For example, the module programmes of one university carry no hours, and one university's work programmes contain no federal competency table. These figures are in-sample, because the patterns were tuned on the same documents. Field-level accuracy for these universities has not been measured, and the released Russian index is at document level.
\item \textbf{Synthetic data.} All synthetic files of the wider project (52 files) are listed with their hashes and excluded from the release.
\end{itemize}

\section*{Usage Notes}
\begin{itemize}
\item \textbf{Editions and cohorts.} For NUST MISIS, use \texttt{edition\_date} (or \texttt{council\_date}) to identify editions. The Russian index has no edition dates: at about half of the 10 sampled universities the same document is served under several cohort labels, so cohort labels must not be read as editions; identical documents can be recognised by \texttt{sha256}.
\item \textbf{Partial Russian index.} The Russian index is a partial slice; per-university completeness differs and is reported in \texttt{ru/crawl\_slice\_at\_stop.json}. Source documents can be retrieved from their URLs and verified against the SHA-256.
\item \textbf{Known defects.} In 42 final-attestation work programmes the extracted title included signature-stamp text; \texttt{title} is cut before the stamp, the normalised title and all identity keys are computed from the cut title, \texttt{title\_raw} keeps the extraction; the list is released.
\item \textbf{Comparison layer.} The comparison layer is a single snapshot of catalogue entries and is not equivalent to work programmes. It supports comparisons that need only catalogue-level fields: the number of courses per department and level, and, where the catalogue states them, the presence and number of prerequisite statements per course. Prerequisite statements are present only for MIT (57\% of courses) and Cornell (50\%); Cornell and KTH carry no units, and UC Berkeley no level. Units are recorded as printed in each catalogue and are not converted to Russian credit units; levels are catalogue-specific. Because several catalogues were collected for selected subjects only (Table~\ref{tab:cat}), course counts are not totals for the universities. A third-party Middle East catalogue corpus~\cite{turaev2026corpus} (CC~BY~4.0) can be combined with it; it is not part of this deposit.
\end{itemize}

\section*{Data Availability}
The dataset is openly available at Zenodo~\cite{ads2026data}, the data and validation archives under CC~BY~4.0 and the code archive under the MIT License. The record comprises three archives: the code archive, the data archive (\texttt{misis/}, \texttt{ru/}, \texttt{comparison/}, \texttt{README.md} with the data dictionary, \texttt{SHA256SUMS} and \texttt{release\_values.json}), and the validation archive.

\section*{Code Availability}
The code archive of the deposit~\cite{ads2026data} contains the MISIS acquisition scripts, the work-programme and study-plan parsers, the linking, validation, release and blind-transcription scripts, the crawler and adapters for further universities. The code is released under the MIT License.

\section*{Author Contributions}
T.O.: conceptualization, data curation, software, writing -- original draft.
M.K.: resources, methodology, validation, writing -- review and editing.
M.M.: software, formal analysis, validation.
D.T.: investigation, data curation.
N.F.: supervision, writing -- review and editing.
Y.R.: validation, resources.
Y.M.: supervision.
A.V.: conceptualization, supervision, writing -- review and editing.
All authors approved the final manuscript.

\section*{Competing Interests}
The authors have no competing interests to declare that are
relevant to the content of this article.

\section*{Funding}
The authors received no specific funding for this work.

\section*{Ethics Statement}
\paragraph{Source documents.} Work programmes and study plans are published by the universities because federal regulation requires it (Order of the Federal Service for Supervision in Education and Science no.~1493 of 4 August 2023). Mandated publication does not transfer copyright: the documents remain the works of the universities and their authors. The full documents are not redistributed. The released tables contain (a) factual fields such as hours, credits, semesters, competency codes, dates and identifiers, which are not protected by copyright (Civil Code of the Russian Federation, art.~1259(5)), and (b) short verbatim text fragments needed to identify and interpret these fields, each attributed to its source document by university, SHA-256 and locator. The fragments in (b) are reproduced as quotations for scientific and informational purposes, to the extent justified by that purpose and 'with mandatory indication of the author's name and the source', as permitted without the consent of the rights-holder and without payment by art.~1274(1)(1) of the Civil Code of the Russian Federation.

The CC~BY~4.0 licence of the deposit applies only to the authors' compilation: its structure, the derived fields and the metadata. The following columns reproduce text as printed in the source documents and remain subject to the rights of the universities: \texttt{topics.label}, \texttt{rpd\_indicators.text}, \texttt{rpd\_competencies.description}, \texttt{plan\_competencies.description},break \texttt{rpd\_req\_items.text}, the course and programme titles in \texttt{misis/} and \texttt{ru/documents.csv} (\texttt{programme}, \texttt{profile}, \texttt{discipline}, \texttt{link\_text}). The free-text goal section of the work programmes is not released. Rights-holders may request the removal of any record from the corresponding author.

\paragraph{Catalogue sources.} The comparison layer was collected from the public course catalogues and APIs of seven universities (Table~\ref{tab:cat}). Only course identifiers, titles, units, department, level and prerequisite statements are released. Course titles and prerequisite statements are short factual statements. The comparison layer remains subject to the terms of the source catalogues.

\paragraph{robots.txt.} Every fetch was logged with the robots.txt verdict for its URL, and the verdict was recorded but not enforced. For NUST MISIS, robots.txt disallows the disclosure path \texttt{/sveden/}; the crawl went ahead on the decision of authors, together with the NUST MISIS co-authors, because the content is mandated public disclosure. In the crawl of further universities, 2{,}079 of the 45{,}322 released records were fetched from paths that robots.txt disallows (2{,}072 from one university and 7 from another); the \texttt{robots} column of \texttt{ru/documents.csv} identifies them. Requests were limited to about one per two seconds per host.

\paragraph{Personal data.} The study involved no human participants and no intervention, and no student data are released. Names of officials and document authors appear where they are printed in the published documents and file names. Processing of personal data that are subject to publication or mandatory disclosure under a federal law is permitted by art.~6(1)(11) of Federal Law no.~152-FZ ``On personal data''. The journal's Human Data Checklist does not apply because the dataset contains no data from research participants, only names published by the universities in their official capacity.

\end{document}